\documentclass[acmsmall]{acmart}

\usepackage{mathrsfs}
\usepackage{mathtools}
\usepackage{bm}
\usepackage{enumerate}
\usepackage{enumitem}

\newcommand{\OMIT}[1]{}

\newcommand{\ct}[2]{\#(#1,#2)}
\newcommand{\Ct}[2]{\#\big(#1,#2\big)}
\renewcommand{\phi}{\varphi}
\newcommand{\dom}{\textsf{dom}}
\newcommand{\monus}{\mathbin{\ooalign{$-$\cr\hidewidth\raisebox{0.88ex}{$.$}\hidewidth}}}

\newcommand{\sem}[2]{\llbracket #1 \rrbracket_{#2}}
\newcommand{\Cyl}{\textrm{Cyl}}
\newcommand{\tup}{\textrm{Tup}}

\title{Can Bag Semantics Be Declarative?}

\author{Leonid Libkin}
\orcid{0000-0002-6698-2735}
\email{l@libk.in}
\affiliation{%
  \institution{RelationalAI}
  \country{France}
}
\affiliation{%
  \institution{University of Edinburgh}
  \city{Edinburgh}
  \country{UK}
}

\begin{abstract}
While first-order logic has a well-established declarative 
semantics that aligns with relational algebra under set
interpretation, semantics under the common bag-based model of database
relations is usually given via algebraic operations. We ask whether it
is possible to extend declarative semantics of first-order formulas
to the bag setting. Our results indicate that this is
impossible. We show that no Tarskian-style declarative bag semantics can be
consistent with basic Boolean operations, 
nor can it reconcile bag-join with bag-intersection. We look at
alternative semantics of first-order and show that they do not help
either. Bag semantics
therefore exists only in the realm of procedural languages, making it
a fundamental mismatch for declarative querying. 
\end{abstract}



\begin{document}

\maketitle

\section{Introduction}

We  start with a provocative question: is SQL a declarative or a
procedural language? We do not mean the entire 4000-page Standard but
the most basic {\tt SELECT-FROM-WHERE}
queries, perhaps extended with aggregation and grouping, something
that is in everyday use by many thousands of programmers. Conventional
wisdom says that it is declarative. Indeed, {\tt SELECT-FROM-WHERE} queries 
are a form of comprehensions that come from expressing logical
conditions, and the official story goes that these basic queries are a natural
programming syntax for first-order formulas in logic.

But is it really so? SQL has a well-defined semantics known as the ISO
SQL Standard \cite{ISO_SQL_Foundation_2023}. In it, under what is known as ``general
rules'' in standardese, and as semantics elsewhere, the exact
semantics of query evaluation is defined. And after looking at it carefully,
one discovers it is very procedural. Roughly, it is given in the  shape of
an algorithm for computing the query output. An implementation need
not follow that particular (often naive) algorithm, but should produce
a result equivalent to it; this is the process we know as query
optimization.

Let us look then at how the standard specifies the evaluation of a {\tt
  SELECT-FROM-WHERE} query. First, it sequentializes it, establishing
the order of clauses; in this simple case, it is
\begin{center}{\tt FROM} followed by
  {\tt WHERE} followed by {\tt SELECT}.
\end{center}
Looking a little deeper into it,
these simple queries fall under the SQL grammar nonterminal
\verb+<query specification>+ which (again for this simplified case) is
the keyword {\tt SELECT}  followed by {\tt <select list>
} and by another nonterminal \verb+<table expression+>. For each row produced by the
\verb+<table expression>+, values of expressions in {\tt <select list>} are output,
keeping duplicates by doing  a linear scan projection.

In turn, \verb+<table expression>+ is \verb+<from clause>+ followed
  -- optionally -- by \verb+<where clause>+, \verb+<group by clause>+,
  and \verb+<having clause>+, {in this order}. The semantics is then sequential: the
  \verb+<from clause>+ is evaluated, and the result is passed onto the
  next one present in the query, then its result onto the next one, 
  etc.

  The semantics of the \verb+<from clause>+ is as follows.  If we have
  tables $T_1,\ldots,T_n$ in {\tt FROM}, apply the
  \verb+<from clause>+ inductively to $T_2,\ldots,T_n$ to obtain
  $T_{2..n}$ and then compute the {\em bag Cartesian product} of $T_1$
  and $T_{2..n}$. The semantics of the \verb+<where clause>+ says: do
  a linear scan of the result of the \verb+<from clause>+ and keep
  each tuple that satisfies the condition.

  Note therefore the very \emph{procedural} flavor of this semantics: compute
  the Cartesian product, do a linear scan while checking a condition,
  potentially group by, aggregate, and apply
  another selection on aggregate values. Why
  instead would we not want to give it declaratively, as
  $$\{(t_i.A_j) \mid t_1 \in T_1, \dots, t_n \in T_n\text{ and
  }(T_1,\dots,T_n,\ t_1,\dots,t_n) \models \theta\}$$
  where $(t_i.A_j)$ is the \verb+SELECT+ list, and $\theta$ is the {condition}
  in \verb+WHERE+? The answer is: because such a semantics works well
  for sets, but for bags it {\em
    does not keep the intended count of duplicates}!

  Let us illustrate this with the following example. Suppose we want
  to define the query capturing the conjunction of two formulas $\phi(x)
  \wedge \psi(x)$, and we already know that those subformulas are
  equivalent to SQL queries producing tables $T_\phi(A)$ and $T_\psi(A)$.
  Using the above comprehension style, we can write this as

  \begin{itemize}
  \item $\{t.A \mid t \in T_\phi, \ (T_\phi, t) \models T_\psi(t)\}$,
    or 
  \item $\{t.A \mid t \in T_\psi, \  (T_\psi,t) \models T_\phi(t)\}$, or
    \item $\{t.A \mid t \in T_\phi, \ t \in T_\psi \}$
    \end{itemize}

  These all look fine and equivalent until one connects these
  expressions with the
  -- as we may assume -- declarative way of expressing these queries
  in SQL:

\OMIT{
  {\tt SELECT} $T_\phi.A$
  {\tt FROM}   $T_\phi$
  {\tt WHERE}  $T_\phi.A$ IN
  ({\tt SELECT} $A$ {\tt FROM} $T_\psi$)

  {\tt SELECT} $T_\psi.A$
  {\tt FROM}   $T_\psi$
  {\tt WHERE}  $T_\psi.A$ IN
  ({\tt SELECT} $A$ {\tt FROM} $T_\phi$)

  {\tt SELECT} $T_\phi.A$
  {\tt FROM}   $T_\phi$, \ $T_\psi$ 
  {\tt WHERE}  $T_\phi.A = T_\psi.A$
}

\smallskip

  \begin{center}
\begin{tabular}[t]{@{}l@{\ }l@{}}
  {\tt SELECT} & $T_\phi.A$ \\
  {\tt FROM}   & $T_\phi$ \\
  {\tt WHERE}  & $T_\phi.A$ {\tt IN} \\
               & \quad({\tt SELECT} $A$ {\tt FROM} $T_\psi$)
\end{tabular}%
\hfill
\begin{tabular}[t]{@{}l@{\ }l@{}}
  {\tt SELECT} & $T_\psi.A$ \\
  {\tt FROM}   & $T_\psi$ \\
  {\tt WHERE}  & $T_\psi.A$ {\tt IN} \\
               & \quad({\tt SELECT} $A$ {\tt FROM} $T_\phi$)
\end{tabular}%
\hfill
\begin{tabular}[t]{@{}l@{\ }l@{}}
  {\tt SELECT} & $T_\phi.A$ \\
  {\tt FROM}   & $T_\phi,\ T_\psi$ \\
  {\tt WHERE}  & $T_\phi.A = T_\psi.A$
\end{tabular}
\end{center}

\smallskip
  
Now suppose some value $a$ appears $n$ times in $T_\phi$ and $m$ times
in $T_\psi$. How many times will it appear in the queries that are
supposed to express intersection? The answers for the three queries
above are:
\begin{itemize}
\item $n$, 
\item $m$, and
\item $n\cdot m$
\end{itemize}
respectively. None of these, incidentally, even comes close to
capturing the standard 
intersection semantics of bags, which should give us the $\min(n,m)$
answer. In fact, to generate it, SQL had to explictly add the
operation {\tt INTERSECT ALL} to make it easier for programmers to
express it, for otherwise it would need a query with aggregation or window functions.

Suddenly the simple connective $\wedge$ of first-order logic poses a
problem, and this problem stems from the fact that the declarative
semantics of first-order logic {\em does not keep the count of
  duplicates}.  So the procedural flavor of SQL's semantics as
specified in the Standard is a price to pay for having duplicates.

  But that leads to a natural question: \underline{\em can we have a declarative
    bag semantics}?

\smallskip

  For set-based languages, we have a gold standard
  of a declarative semantics from logic, namely the Tarskian semantics
  of logical formulas $(D,\eta)\models \phi$, where $\phi$ is a
  formula, $D$ is a database, and $\eta$ is an assignment of values to
  free variables. Most of the paper is dedicated to the question
  whether we can have a natural analog of Tarskian semantics that
  accounts for multiplicities. We also look at some alternative ways
  of presenting semantics of first-order, reaching conclusions similar
  to the Tarskian case.

  To have a point of reference for bag-based languages, we look at
  what dominates not only in the semantics of the Standard but also in
  the research literature. There we find a procedural definition of
  the semantics that relates the number of occurrences of tuples in
  arguments to the number of occurrences in the result of an
  operation, typically from relational algebra. For example, if a
  tuple $\bar a$ occurs $n$ times in $R$, and $m$ times in $S$, then
  it occurs $n+m$ in their bag union, $\min(n,m)$ times in their bag
  intersection, and $\max(n-m,0)$ times in their bag difference. Also, if $\bar a$ occurs $n$ times in $R$ and 
  $\bar c$ occurs $k$ times in $T$, then $(\bar a, \bar c)$ occurs
  $n\cdot k$ times in $R\times T$. Such a semantics was proposed in
  \cite{Albert91} based on the then very young SQL, and then thoroughly
  investigated in the 1990s \cite{GrumbachM96,LibkinW97}. For Datalog
  extensions, bag semantics is procedural too: it is based on counting
  derivation trees \cite{MumickPirahesh1990} or applying the chase to
  reduce to set semantics \cite{BertossiGottlobPichler2019}.

 If we were to have a declarative bag semantics, we would 
 want some (ideally high) degree of consistency with the expected interpretation of
 bag algebra operations. For Boolean connectives, those would be: 

\begin{itemize}
    \item $\phi(\bar x)\vee \psi(\bar x)$ is consistent with bag union;
    \item $\phi(\bar x)\wedge \psi(\bar x)$ is consistent with bag intersection;
    \item $\phi(\bar x)\wedge\neg \psi(\bar x)$ is consistent with bag difference.
\end{itemize}

Our first result concerning Tarskian semantics says that this is
impossible. In fact, being consistent with either intersection and
difference at the same time, or union and difference at the same time,
is impossible.

But what if we restrict ourselves just to conjunctive queries? In
fact, in the literature we do find definitions of the semantics of
conjunctive queries under bag semantics. It is given by a
sum-of-products formula; the approach dates back to about the same
time for both conjunctive queries
\cite{ChaudhuriV93,ioannidis1995containment} (though it was not
explicit in the former) and the closely related setting of constraint
satisfaction \cite{bistarelli1997semiring}. The definition became
widely adopted (see, e.g., \cite{HernichK17,KonstantinidisM19}) and
extended to semi-ring and probabilistic semantics
\cite{graedel2021semiring,cheney2009provenance,SuciuORK11}. To
illustrate it, consider a conjunctive query $q(x,y)
\ \mbox{:--}\ R(x,z), S(z,y)$ over relations $R(A,B)$ and
$S(C,D)$. The number of occurrences of a tuple $(a,c)$ in the result
is given by
$$\sum_{b} \Ct{(a,b)} R \cdot \Ct{(b,c)} S\, ,$$
where $\ct {\bar t} T$ is the number of occurrences of tuple $\bar t$
in table $T$. Where does this expression come from? One can easily see that this is
exactly what the translation of $q$ into algebra as
$\pi_{A,D}\big(\sigma_{B=C}(R \times S)\big)$ would give us.
But why this particular translation? Basically, because we know it
works over sets -- though some others would work too. It would have
been much nicer of course to capture this expression directly by a {\em
  declarative} Tarskian semantics rather than by a detour via algebra.

Our second result concerning Tarskian semantics shows that this wish
is, however, inconsistent with capturing the bag semantics of
intersection. In other words, we cannot provide a declarative bag
semantics that is consistent with the fundamental operations of join
and intersection.

We then look at possible workarounds and conclude that none of those
works properly with bags. One of them concerns changing the definition
of assignment: instead of mapping variables to values, it maps
variables to entries in a database. For example, if value 42 occurs 3
times in the database, there will be three partial mappings $x \mapsto
42$ instead of just one in the usual semantic definition. We look at
this way of doing things and quickly dismiss it as having no chance to
work. 
The second looks at the algebraic semantics of first-order logic, and
the third changes gears somewhat and looks at tuple relational
calculus, with all of them again reaching similar conclusions.

Bag semantics therefore exists only in the realm of procedural
languages. It is a bad fit for declarative ones, and is a primary
reason SQL resorts to a very procedural formal semantics even for the 
simplest queries. This is yet another argument for ditching bag
semantics and returning to Codd's original model of relations as {\em
  sets} of tuples of atomic values \cite{Codd71} (Codd himself called
bags ``corrupted relations'' \cite{codd-book}). This model, while
abandoned by SQL databases, was pursued in other proposals such as
Tutorial D \cite{DarwenDate1995} and various Datalog engines
\cite{logicblox,souffle}, and was recently shown to be implementable both in research prototypes \cite{remy-cidr} and 
in an industrial-strength language with multiple applications
\cite{Rel1,Rel2}. It is these recent considerations that gave rise to
this paper, which could have (and perhaps should have) been written 40
years ago when SQL design choices were  still open to discussion. Its goal
now is to serve as further evidence of having taken a wrong turn back
then, to encourage alternative approaches. 

\medskip
\noindent
{\bf Organization.}  In Section \ref{old-sem:sec} we briefly recall
the standard set-based semantics of FO and bag-based semantics of
relational algebra.  In Section \ref{bad-semantics:sec} we introduce a
quick thought experiment: we walk through what might look like a possible
bag-based Tarskian semantics of FO. We show that the semantics we
construct leads to inconsistencies, and before the reader asks ``but
can we tweak it perhaps'', we show that {\em every} Tarskian bag
semantics leads to logical inconsistencies.  In Section
\ref{boolean:sec}, we show that consistency cannot be achieved for
Boolean connectives, and in Section \ref{cq:sec} we prove the same for
conjunctive queries. In Section \ref{ext:sec} we look at
possible workarounds, and conclude that none of them works either.
We conclude in Section \ref{concl:sec} with an analysis of potential
implications of our results.

\section{Declarative set semantics and procedural bag semantics}
\label{old-sem:sec}

\paragraph*{Notations}
We shall use the following minimalistic set of standard notations:
\begin{itemize}
  \item $D$ stands for a relational database of some fixed vocabulary
    whose elements come from a fixed set $U$.
   \item $\dom(D)\subset U$ is the set of all elements of $U$ that occur in $D$.
    \item FO stands for first-order logic (over the relational
      vocabulary of $D$).
      \item $\eta$ is an assignment, i.e., a partial map from
        variables to $U$.
        \item $\eta[(x_1,\ldots,x_n)\mapsto (a_1,\ldots,a_n)]$ is an
          assignment that is defined on $\{x_1,\ldots,x_n\}$ and maps
          each $x_i$ into $a_i$, for $i=1,\ldots,n$.
          \item $\eta[a/x]$ is an assignment that is the same as
            $\eta$ except it is also defined on $x$ and maps it into
            $a$.
\end{itemize}

Database relations could be sets or bags depending on the
context. When they are bags, we write
$\ct {\bar u} R$ for the number of occurrences of a tuple $\bar u$ in
relation $R$. For sets of course it is always 1 ($\bar u \in R$) or 0
($\bar u \not\in R$).

\paragraph*{Declarative set semantics}
For completeness, recall the standard Tarskian semantics of FO:
$(D,\eta)\models\phi$ says that $\phi$ is true in $D$ (where each relation is  a set) under an
assignment $\eta$ that is defined on its free variables. 
\begin{itemize}
    \item $(D,\eta) \models R(\bar x)$ if $\eta(\bar x)$ is a tuple in $R$;
    \item $(D,\eta) \models x=y$  if $\eta(x)=\eta(y)$. 
    \item $(D,\eta) \models \phi\wedge\psi$  if $(D,\eta) \models \phi$ and $(D,\eta) \models \psi$.
    \item $(D,\eta) \models \phi\vee\psi$  if $(D,\eta) \models \phi$
      or $(D,\eta) \models \psi$.
       \item $(D,\eta) \models \neg\phi$  if $(D,\eta) \models \phi$
         is not true. 
    \item $(D,\eta) \models \exists x \phi$  if $(D,\eta[a/x]) \models \phi$ for some $a \in \dom(D)$.
    \item $(D,\eta) \models \forall x \phi$  if $(D,\eta[a/x]) \models \phi$ for all $a \in \dom(D)$.
\end{itemize}
Then for a formula $\phi(\bar x)$, where we explicitly indicated free
variables, the result of its evaluation on $D$ is defined as 
$$\phi(D) \ = \ \{\bar a \text{ over }\dom(D) \mid (D,\eta[\bar x \mapsto \bar a]) \models \phi\}\,.$$
This is a declarative definition: we say when a formula is satisfied,
not how to check it.

\paragraph*{Procedural bag semantics}
For bags, on the other hand, one resorts to a version of relational
algebra to give a semantics to queries. Doing so makes it easier to
account for duplicate counts. Specifically, for an algebra expression
$e$, one defines $\ct {\bar a} {e(D)}$ inductively on the structure of
expression $e$. Assuming a standard presentation of relational algebra
built from relation names with operations of selection $\sigma_\theta$, projection $\pi_\alpha$, union,
intersection, difference, and Cartesian product $\times$, the
definition of the semantics is as follows. For a relation $R$ and a
tuple $\bar a$, the database gives us $\ct {\bar a} R$. For the rest,
we follow the standard definitions \cite{Albert91,GrumbachM96,LibkinW97}:

\begin{itemize}
    \item $\ct {\bar a} {\sigma_\theta(e(D))}$ is 
    $\ct {\bar a} {e(D)}$ if $\bar a$ satisfies $\theta$ and $0$ otherwise.
    \item $\ct {\bar a} {\pi_{\alpha}(e(D))}$ is 
    $\sum_{\bar b} \Ct {(\bar a,\bar b)} {e(D)}$, where we sum over
       tuples over attributes other than those in $\alpha$.
    \item $\ct {\bar a} {e_1\cup e_2(D)}$ is 
    $\ct {\bar a} {e_1(D)} + \ct {\bar a} {e_2(D)}$ 
    \item $\ct {\bar a} {e_1\cap e_2(D)}$ is 
    $\min\big(\ct {\bar a} {e_1(D)},\  \ct {\bar a} {e_2(D)}\big)$ 
    \item $\Ct {\bar a} {e_1 - e_2(D)}$ is 
    $\ct {\bar a} {e_1(D)} \monus \Ct {\bar a} {e_2(D)}$ 
    \item $\Ct {(\bar a,\bar c)} {e_1\times e_2(D)}$ is 
    $\ct {\bar a} {e_1(D)} \cdot \ct {\bar c} {e_2(D)}$ 
\end{itemize}

Recall that $n \monus m$ is $n-m$ if $n\geq m$ and $0$ if $n <
m$. 
This semantics is directly motivated by what SQL does. Indeed, 
the semantics of $\cup, \cap$, and $-$ is SQL's semantics of
\verb+UNION ALL+, \verb+INTERSECT ALL+, and \verb+EXCEPT ALL+,
respectively. The semantics of $\times$ is exactly the semantics of the product in the {\tt FROM} clause. The semantics of projection $\pi_\alpha$ is precisely the semantics of the {\tt SELECT} clause (assuming $\alpha$ lists attributes that are selected), while selection $\sigma_\theta$ does exactly what SQL's {\tt WHERE} clause does by applying a condition tuple-by-tuple and keeping duplicate counts.

\section{How could we make bag semantics declarative?}
\label{bad-semantics:sec}

What would be a natural {\em declarative} analog of the Tarskian
semantics for FO over bags? We invite the reader to a thought
experiment: let us try to construct such a semantics together, in a
reasonable way, to see what might go wrong. And before the reader
disagrees with the choices made, we emphasize that this section is
just an appetizer to see what can go wrong with a declarative bag
semantics. But no matter what other choices we make, something will always go
wrong! We will prove this in the subsequent sections.

We need to know not only whether a formula
is satisfied on a tuple, but also {\em how many times} it is
satisfied. Thus, for $\phi(\bar x)$, 
we would need to define 
$$(D,\eta) \models_k \phi$$
meaning that $\phi(\eta(\bar x))$ is satisfied $k$ times and
$\phi(D)$ thus contains exactly $k$ copies of $\eta(\bar x)$.

How would such a bag semantics look? The base case is clear: $(D,\eta)
\models_k R(\bar x)$ if the tuple $\eta(\bar x)$ occurs $k$ times in
$R$.
For others, we can have rules that, similarly to the set semantics of
FO, build it inductively on the structure of the formula. The only
difference is that this time, together with the satisfaction relation,
we also have to specify how many times it holds. Hence, the rules for
Boolean connectives will look like: 
\begin{itemize}
  \item If $(D,\eta) \models_k \phi$ and $(D,\eta)\models_m \psi$, then
    $(D,\eta) \models_{f_{\vee}(k,m,D,\eta)} \phi\vee \psi$;
    \item If $(D,\eta) \models_k \phi$ and $(D,\eta)\models_m \psi$, then
    $(D,\eta) \models_{f_{\wedge}(k,m,D,\eta)} \phi\wedge \psi$;
    \item If $(D,\eta) \models_k \phi$, then
      $(D,\eta) \models_{f_{\neg}(k,D,\eta)} \neg\phi$
\end{itemize}
for some functions $f_\vee$, $f_\wedge$, and $f_\neg$ that depend on the 
numbers of times subformulas are satisfied, and also potentially on
$D$ and $\eta$. 
 For quantifiers, we can then apply $f_\vee$ for $\exists$ and $f_\wedge$
 for $\forall$ for all elements of the domain.

 Again, just as a thought experiment, let us try a very simple declarative
 bag semantics following this idea, and then see what can possibly go wrong.
 In  the spirit of bag operations for union and intersection, we shall
 use addition for $f_\vee$, and $\min$ for $f_\wedge$. Below we use the
 notation $N$ for $|\dom(D)|$, and assume that $\bar a$ refers to
 tuples over $\dom(D)$ and $a,b$ to elements of $\dom(D)$.  
 \begin{itemize}
\item If $\ct {\bar a} R = k$ then $(D, \eta[\bar x\mapsto \bar
  a])\models_k R(\bar x)$
\item If $a=b$ then $(D,\eta[(x,y) \mapsto (a,b)]) \models_1 x=y$;
  if $a\neq b$ then $(D,\eta[(x,y) \mapsto (a,b)]) \models_0 x=y$.
\item If $(D,\eta)\models_k\phi$ and $(D,\eta)\models_m
  \psi$ then $(D,\eta)\models_{k+m}\phi\vee\psi$  
 \item If $(D,\eta)\models_k\phi$ and $(D,\eta)\models_m
   \psi$ then $(D,\eta)\models_{\min(k,m)}\phi\wedge\psi$
 \item If $(D,\eta)\models_k\phi$ then
   $(D,\eta)\models_{N^{|\eta|} \monus k}\neg\phi$

 \item $(D,\eta)\models_k \exists x\ \phi$ where $k = \sum\{m_a \mid a \in
   \dom(D) \text{ and } (D,\eta[a/x])\models_{m_a}\phi\}$    
 \item $(D,\eta)\models_k \forall x\ \phi$ where $k = \min\{m_a \mid a \in
   \dom(D) \text{ and } (D,\eta[a/x])\models_{m_a}\phi\}$    
 \end{itemize}  

The rule for negation says that if $\phi$ is satisfied $k$ times under
$\eta$, then it is not satisfied in all other tuples over the domain
whose arity is the same as that of the tuple of variables on which
$\eta$ is defined, with monus instead of minus ensuring that the
number of occurrences is always non-negative.

These rules are not fully sufficient yet. We need to say what happens
when the 
formula does not change but the assignment does. 
This is necessary for the 
conjunction and disjunction rules above since they assume {\em the same} $\eta$
for both sides, in line with SQL's semantics of union and intersection,
requiring that relations be of the same arity. For example, to define
$(D,\eta) \models_k R(x) \vee S(y)$, we need $\eta$ defined on $x$ and
$y$. The inductive rules for subformulas give us only
$(D,\eta_x)\models_m R(x)$ and $(D,\eta_y) \models_n S(y)$, with
$\eta_x$ defined on $x$ and $\eta_y$ defined on $y$. We thus need a
rule that expands the assignments, which are partial functions.
In the case of sets, this is a non-issue, as $(D,\eta)\models \phi$
implies $(D,\eta')\models \phi$ for every $\eta'$ that expands
$\eta$. For the $\models_k$ notion, however, we need to consider how
expanding the assignment affects the number of duplicates.

We now propose two ways of defining the semantics under an expanded
assignment. Assume that $x$ is {\em not} among  free variables $\bar y$ of $\phi$.
\begin{itemize}
\item Rule 1: If $(D,\eta)\models_k\phi$, then $(D,\eta[a/x])\models_k
 \phi$. That is, similarly to the set case, expanding the assignment does not
 affect satisfaction. 
 \item Rule 2: If $(D,\eta)\models_k\phi$, then
   $(D,\eta[a/x])\models_{k\cdot N_a}
 \phi$ where $N_a$ is the number of times $a$ occurs in $D$. Then for each
 occurrence of $a$ in $D$, we produce  $k$ copies of $\eta(\bar y)$
 that satisfy $\phi$.
\end{itemize}


All of these rules -- for atoms, Boolean connectives, quantifiers,
and expanding assignments -- initially look quite reasonable. However,
they do not withstand scrutiny. Let us give two examples where things
go wrong.

\begin{itemize}
  \item {\em Example 1: difference}. We would naturally expect
    difference to be expressed by $R(x)\wedge \neg S(x)$, assuming for
    simplicity single-attribute relations. Let $a$ occurs $k$ times in
    $R$ and $m$ times in $S$. The algebraic rule for $R-S$ says then
    that $a$ 
    occurs $k\monus m$ times in it. The above semantics however
    tells us that the number of occurrences of $a$ is $\min(k,N\monus m)$,  which is easily seen to be
    different from $k \monus m$. Hence, difference is not consistent with
    the rules for 
    intersection and negation. 
 \item {\em Example 2: conjunction and join}. We would expect
   $T(x,y) \wedge U(y,z)$ to express the join of $T(A,B)$ and
   $U(B,C)$. Assume $\Ct {(a,b)} T = k$ and $\Ct {(b,c)} U
   =m$. Algebraically, the join expression is $\pi_{A,T.B,C}\big(\sigma_{T.B=U.B}(T
   \times U)\big)$, and the number of occurrences of a tuple $(a,b,c)$
   in it is easily seen to be $k\cdot m$. However, it would be
   $\min(k,m)$ with Rule 1 for expanding assignments, and $\min(k\cdot
   N_c, m\cdot N_a)$ with Rule 2, with both again 
   easily seen to be different from $k\cdot m$. Hence, in this logical semantics join
   and intersection are not consistent.
 \end{itemize}


So what, one might say: you introduced {\em some} semantics, as a
first attempt, and got a few inconsistencies. Now let us go back to
the drawing board and find out how to eliminate them.  Maybe we need
an as yet unseen Rule 3, or perhaps a different rule for negation.  Our
goal now is to show that this is \emph{impossible}. Every Tarskian bag
semantics of FO will necessarily have incompatibilities with the well-established bag semantics of algebraic operations, and with our
expectations of how logic should translate into algebra.

\section{Inconsistencies with Boolean connectives}
\label{boolean:sec}

We want some minimal level of consistency with the usual bag
operations, at least at the level of basic bag manipulations such as
union, intersection, and difference.
That is, assume we have two formulas $\phi(\bar x)$ and
$\psi(\bar x)$. Note the identical tuples of free variables: then
disjunction corresponds to union, conjunction to intersection, etc.

Thus, we would want:

\begin{itemize}
    \item $\phi(\bar x) \vee \psi(\bar x)$ to correspond to bag union;
    \item $\phi(\bar x) \wedge \psi(\bar x)$ to correspond to bag intersection; 
    \item $\phi(\bar x) \wedge \neg\psi(\bar x)$ to correspond to bag difference.
\end{itemize}

Let us reformulate this now:

\begin{enumerate}
    \item[{\bf (1)}] if $(D,\eta) \models_k \phi(\bar x)$ and $(D,\eta) \models_m \psi(\bar x)$, then
    $(D,\eta) \models_{k+m} \phi(\bar x)\vee \psi(\bar x)$; 
    \item[{\bf (2)}]  if $(D,\eta) \models_k \phi(\bar x)$ and $(D,\eta) \models_m \psi(\bar x)$, then
    $(D,\eta) \models_{\min(k,m)} \phi(\bar x)\wedge \psi(\bar x)$; 
     \item[{\bf (3)}]  if $(D,\eta) \models_k \phi(\bar x)$ and $(D,\eta) \models_m \psi(\bar x)$, then
    $(D,\eta) \models_{k \monus m} \phi(\bar x)\wedge \neg \psi(\bar x)$. 
\end{enumerate}

We call any such semantics {\em consistent with bag operations}. We show next that there is no declarative bag semantics that is consistent with bag operations. 

In fact we show an even stronger result: there is no semantics that makes intersection consistent with difference, and no semantics that makes union consistent with difference.

\begin{theorem}
  \label{no-boolean} 
There is no Tarskian bag semantics of FO queries such that {\bf (2)} and {\bf (3)} above hold at the same time. 
Also there is no semantics  that it satisfies De Morgan laws for which {\bf (1)} and {\bf (3)} above hold at the same time. 
\end{theorem}

\begin{proof}
 Assuming we have a Tarskian bag semantics for FO formulas, we must have a rule for negation: $(D,\eta)\models_k\phi$ implies $(D,\eta)\models_{f(k,D,\eta)}\neg\phi$ for some function $f$ that depends on $k, D$, and $\eta$. Now assume that 
 {\bf (2)} and {\bf (3)} hold at the same time. Consider a database $D$ with three relations $R$, $S$, $T$, and a constant $a$ that occurs $r$ times in $R$, $s$ times  in $S$, and $t$ times in $T$, with all $r,s,t > 0$. 
 Thus we have $(D,\eta[x\mapsto a])\models_r R(x)$ and likewise for $S$ and $T$. Assume further that $r \monus s > t$. 

Let $g(k) = f(k,D,\eta[x \mapsto a])$. Consider $\phi(x)=R(x)\wedge\neg S(x)$. Then by definition we have $(D,\eta[x \mapsto a])\models_{g(s)}\neg S(x)$. Since we assume a semantics consistent with bag operations, we must have $(D,\eta[x \mapsto a]) \models_{\min(r,g(s))} \phi(x)$. At the same time, since $\phi$ expresses the difference of $R$ and $S$, we must have $\min(r,g(s)) = r \monus s$. Applying the same argument to $T(x)\wedge \neg S(x)$ we get $\min(t,g(s)) = t \monus s$. 

Now look at $\min(r,g(s)) = r \monus s$. Assume $r \geq g(s)$. Then $g(s)=r \monus s$. We know that $r - s = r\monus s > t$ and hence $g(s) > t$. Thus, $\min(t,g(s)) = t$, which we know must equal $t \monus s$, which can only happen if $s=0$. This contradicts the assumption $s>0$. 
Next, assume that $r < g(s)$. Then $\min(r,g(s))=r$, which at the same time must equal $r \monus s$, which again only happens if $s=0$, again contradicting the assumption $s > 0$. These contradictions show that no Tarskian bag semantics of negation is consistent with intersection and difference. 

Next we move to the second statement. Assuming relations $R$ and $S$ as above, and De Morgan laws, we have that $R(x) \wedge \neg S(x)$ is equivalent to $\neg (\neg R(x) \vee S(x))$. Thus, $(D, \eta[x\mapsto a]) \models_{g(r) + s} \neg R(x) \vee S(x)$ for the same $g(\cdot)$ as above, and hence $(D, \eta[x\mapsto a]) \models_{g(g(r) + s)} \neg(\neg R(x) \vee S(x))$. Hence, if union and difference are consistent with their  usual bag interpretations, we must have $g(g(r)+s) = r \monus s$. In particular, $g(g(r))=r$ and $g(g(r)+s)=0$ when $s \geq r$.

Now assume there is a value $r$ so that $g(r) > 0$ and choose the smallest such; we denote it by $n$. If $k > n+g(n)$, then $g(k) = g\big(g(n) + (k-g(n))\big) = n \monus (k-g(n)) = 0$ since $n < k-g(n)$. Thus, the cardinality of the range of $g$ is at most $n+g(n)$. This contradicts $g(g(r)+s) = r \monus s$ though, as $r \monus s$ can take arbitrary values. Hence we conclude $g$ is identically zero, but that again contradicts $g(g(r)+s) = r \monus s$, showing incompatibility of {\bf (1)} and {\bf (3)} and De Morgan laws.
\end{proof}

\section{Inconsistencies with Conjunctive Queries}
\label{cq:sec}

The essence of the impossibility result we show in this section is
that one cannot give a declarative bag semantics to
conjunction that captures intersection when free variables of
subformulas are the
same, and join when they are different.

To dive deeper, consider again the query $\phi(x,y) = R(x,y) \wedge
S(x,y)$. We normally associate this with intersection $R \cap S$, and
hence the number of occurrences of a tuple $(a,b)$ in the output
should be $\min\Big(\Ct {(a,b)} R, \Ct {(a,b)} S\Big)$. On the other hand, 
consider $\psi(x,y,z) = R(x,y) \wedge S(x,z)$. This is clearly a join. 
Assuming relations $R(A,B)$ and $S(A,C)$, we would write it as: 

\begin{verbatim}
SELECT R.A, R.B, S.C 
FROM   R, S 
WHERE  R.A=S.A
\end{verbatim}

\noindent 
and thus would expect the number of occurrences of a tuple $(a,b,c)$ in the output to be 
$\Ct {(a,b)} R \cdot \Ct {(a,c)} S$. This also
corresponds to the relational algebra translation
$\pi_{R.A,B,C}\big(\sigma_{R.A=S.A}(R \times S)\big)$. 

A declarative semantics of conjunction is called {\em join-intersection}
consistent if it works as shown above (a formal general definition is
below). We will show that this is impossible.

As in Section \ref{bad-semantics:sec}, we need an {\em extension} rule
for the semantics. Normally in set-based FO semantics, if
$(D,\eta)\models\phi$ and $\eta\subset\eta'$ then
$(D,\eta')\models\phi$. We tacitly need this when defining semantics
of conjunction and disjunction. For example, the rule if
$(D,\eta)\models\phi$ and $(D,\eta)\models\psi$ then
$(D,\eta)\models\phi\wedge\psi$ assumes that the assignment $\eta$ is
defined on all free variables of $\phi$ and $\psi$, which is
potentially a proper superset of the free variables of either $\phi$ or $\psi$. Thus,
we are completely okay talking about an assignment being defined
outside of the set of free variables of a formula.

For bag semantics, this is essential too, but it may change how many
times the satisfaction of a formula on a tuple is witnessed.
In Section \ref{bad-semantics:sec} we tried two options (one mimics the set approach, the other multiplies the number of times a formula is satisfied). 
In the most general way, we now  simply assume there is a function that defines the
number of times a tuple is satisfied when an assignment is
extended. It must depend on how many times a tuple was satisfied
originally, the database, and the original and the expanded assignments. That is, for some function $g$, 
%
\begin{equation}
\label{ext-eq}
     \text{if }
(D,\eta)\models_k\phi \text{ and }\eta\subset\eta', \text{ then }(D,\eta')\models_{g(k,D,\eta,\eta')}\phi 
\end{equation}
We then say that a declarative semantics $\models_k$ with such an extension rule
for a function $g$ is {\em join-intersection
  consistent} if it is:  

\begin{itemize}
    \item {\em Consistent with intersection}, i.e., when formulas have the same free variables, it produces bag intersection: if $(D,\eta)\models_k \phi(\bar x)$ and $(D,\eta)\models_m \psi(\bar x)$ then $(D,\eta)\models_{\min(k,m)} \phi(\bar x)\wedge\psi(\bar x)$;
    \item {\em Consistent with join}, i.e., if formulas have different free variables, it produces bag join: if $(D,\eta)\models_k \phi(\bar x,\bar y)$ and $(D,\eta')\models_m \psi(\bar x,\bar z)$ then $(D,\eta\cup\eta')\models_{k\cdot m} \phi(\bar x, \bar y) \wedge\psi(\bar x,\bar z)$. 
\end{itemize}

In Section \ref{bad-semantics:sec} we tried two versions of such a
function $g$,
and saw that both failed our requirements. It turns out that no declarative
bag semantics could possibly  satisfy them. 

\begin{theorem}
  \label{no-join-intersection}
There is no declarative bag semantics for conjunction that is consistent with join and intersection. 
\end{theorem}

\newcommand{\etaabc}{\eta[(x,y,z) \mapsto (a,b,c)]}
\newcommand{\etaab}{\eta[(x,y) \mapsto (a,b)]}
\newcommand{\etaac}{\eta[(x,z) \mapsto (a,c)]}

\begin{proof}
Take binary relations $R$ and $S$ and consider a query $\phi(x,y,z) = R(x,y) \wedge S(x,z)$. Take a database $D$ and a tuple $(a,b,c)$; let $n = \Ct{(a,b)} {R}$ and $m=\Ct{(a,c)} {S}$.  
Now let us see two ways of calculating $k$ so that $(D,\etaabc)\models_k \phi$. The first is consistent with join: since $(D,\etaab)\models_n R(x,y)$ and 
$(D,\etaac)\models_m S(x,z)$, we  then have 
\begin{equation}
\label{proof-join-eq}
    (D,\etaabc)\models_{n\cdot m} \phi(x,y,z)\,.
\end{equation} For the second way, we use the idea of extension: since $(D,\etaab)\models_n R(x,y)$, then 
$$(D,\etaabc)\models_{g(n,D,\etaab,\etaabc)} \chi_R(x,y,z)$$ where $\chi_R(x,y,z)$ is $R(x,y)$ seen as a formula in three free variables $x,y,z$.
Likewise, since $(D,\etaac)\models_m S(x,z)$, then 
$$(D,\etaabc)\models_{g(m,D,\etaac,\etaabc)} \xi_S(x,y,z)$$ where $\xi_S(x,y,z)$ is $S(x,z)$, again seen as a formula in three free variables $x,y,z$.
Combining these two, we use intersection consistency to conclude that for 
$$M = \min\left(
\begin{array}{l}g(n,D,\etaab,\etaabc),\\
g(m,D,\etaac,\etaabc)
\end{array}\right)$$
we have 
\begin{equation}
\label{proof-int-eq}
    (D,\etaabc)\models_M \chi_R(x,y,z) \wedge \xi_S(x,y,z)
\end{equation} with $\chi_R(x,y,z) \wedge \xi_S(x,y,z)$ being of course $\phi(x,y,z)$. 

Let us now define
\begin{itemize}
    \item $f(u) = g(u,D,\etaab,\etaabc)$, and 
    \item $h(u) = g(u,D,\etaac,\etaabc)$.
\end{itemize}
 We therefore conclude from the consistency of join and intersection and equations (\ref{proof-join-eq}) and (\ref{proof-int-eq}) that 
\begin{equation}
\label{min-prod-eq}
   \min(f(n), h(m)) = n\cdot m\,. 
\end{equation}

Next we expand this construction. 
    We take four binary relations $R_1, R_2$, and $S_1, S_2$ and look at queries $\phi_{ij}(x,y,z) = R_i(x,y) \wedge S_j(x,z)$ for $i, j = 1,2$. Take a database $D$ and a tuple $(a,b,c)$; let $n_i = \Ct{(a,b)} {R_i}$ and $m_i=\Ct{(a,c)} {S_i}$ for $i=1,2$. We assume that all four of these numbers are distinct primes. The previous considerations, and the observation that functions $f$ and $h$ do not depend on exact relation names, then tell us that we have four equalities $\min\big(f(n_i), h(m_j)\big) = n_i\cdot m_j$ holding simultaneously if there is a declarative bag semantics that is  consistent with join and intersection. We now show that this is impossible.

We start the analysis with $\min(f(n_1),h(m_1))=n_1\cdot m_1$.

{\em Case 1}: Assume that $f(n_1) \leq h(m_1)$ and thus
$f(n_1)=n_1\cdot m_1$. Next we know that $n_1\cdot m_2 =
\min(f(n_1),h(m_2)) = \min(n_1\cdot m_1, h(m_2))$. Since all $n_i$s
and $m_j$s are distinct primes, this tells us that $h(m_2)=n_1\cdot
m_2$ and that further $n_1\cdot m_2 < n_1\cdot m_1$, i.e., $m_2 <
m_1$. Next consider the equality $n_2\cdot m_2 =
\min(f(n_2),h(m_2))$. Since we know what $h(m_2)$ is, and no two products
of these primes could be the same, we conclude that $f(n_2)=n_2\cdot
m_2$ and hence $f(n_2) < h(m_2)$, i.e., $n_2\cdot m_2 < n_1\cdot m_2$,
and thus $n_2 < n_1$. Finally we look at $n_2\cdot m_1 =
\min(f(n_2),h(m_1))$. Since we know that $f(n_2)$ is given by an
expression different from $n_2\cdot m_1$, from primality we conclude
that $h(m_1) = n_2\cdot m_1$, and that $h(m_1) < f(n_2)$. The latter
then says $n_2\cdot m_1 < n_2 \cdot m_2$, implying $m_1 < m_2$ and
contradicting $m_2 < m_1$ established earlier.

{\em Case 2}: Now assume that $h(m_1) < f(n_1)$, implying
$h(m_1)=n_1\cdot m_1$. Thus we have $n_2 \cdot m_1 =
\min(f(n_2),h(m_1)) = \min(f(n_2),n_1\cdot m_1)$ and hence
$f(n_2)=n_2\cdot m_1$. Moreover $f(n_2)$ must be strictly less than
$h(m_1)$ and hence $n_2\cdot m_1 < n_1 \cdot m_1$ and $n_2 <
n_1$. Next we have $n_2\cdot m_2 = \min(f(n_2),h(m_2)) = \min(n_2\cdot
m_1,h(m_2))$ implying $h(m_2)=n_2\cdot m_2$ and $h(m_2) < f(n_2)$,
i.e., $n_2\cdot m_2 < n_2\cdot m_1$ and thus $m_2 < m_1$. Finally
$n_1\cdot m_2 = \min(f(n_1),h(m_2)) = \min(f(n_1),n_2\cdot m_2)$
implying $f(n_1) = n_1\cdot m_2$ and $n_1\cdot m_2 = f(n_1) < h(m_2) =
n_2\cdot m_2$. Hence, $n_1 < n_2$, contradicting $n_2 < n_1$
established earlier.

 These two contradictions show that (\ref{min-prod-eq}) is impossible for $n_1,n_2,m_1,m_2$ as chosen, hence proving the result. 
\end{proof}

We conclude the section with further remarks on the commonly used sum-of-products semantics of conjunctive queries under bag semantics, cf.~\cite{ioannidis1995containment,HernichK17}. As already mentioned, it comes from viewing a conjunctive query $q(\bar x) \ \mbox{:--} \ R_1(\bar u_1),\dots,R_n(\bar u_n)$ as an algebra expression $\pi_{\bar x}\big(\sigma_\theta(R_1 \times \cdots \times R_n)\big)$ where $\theta$ expresses the join condition equating attributes in positions that have the same variable. But this is just one expression that, {\em over sets}, captures the usual FO semantics of $q$. There are multiple others. For example, queries $q_1(x) \mbox{:--} R(x,y_1),R(x,y_2)$ and $q_2(x) \mbox{:--} R(x,y)$ are equivalent over sets. Translating them into algebra gives two different expressions for the count of an element $a$ in the output: either $\sum_b \Ct {(a,b)} R^2$, or  $\sum_b \Ct {(a,b)} R$. What makes one better than the other? One could argue that the translation into a single projection is somehow "canonical", but this is a weak argument because again it relies on the set intuition to give semantics over bags. One could also argue that this canonical translation gives us a count of homomorphisms from the tableau of a query to the database. But again, this is a natural generalization of the existence-of-homomorphism semantics of conjunctive queries, which we accept because it captures the well-defined declarative semantics of conjunctive queries as a subset of FO. That is, every attempt to justify a particular bag semantics of conjunctive queries is rooted in our understanding of the declarative semantics of FO over sets, and some equivalent formulation of that semantics, again over sets. This is a weak argument to justify a bag semantics.

\section{What else can we try?}
\label{ext:sec}

Given the negative results of the previous sections, it is natural to
ask: what else can we do? We now try three on-the-surface ideas:
\begin{itemize}
  \item Change the notion of assignments using a definition of     $\dom(D)$ as a bag;
    \item Change the semantics to the algebraic semantics of
      first-order logic;
      \item Change the presentation of the language and use tuple
        relational calculus instead of domain relational calculus
        (FO).
\end{itemize}

We now analyze these three. While not saying that these exhaust all
possibilities of making changes in the language in an attempt to find
a declarative bag semantics, we still think it should be rather
convincing that so many standard approaches to logical semantics fail
to deliver when the data model changes from sets to bags.

\subsection{Domain is a bag}

\newcommand{\Pos}{\textrm{Pos}}
\newcommand{\pvalue}{\omega}

The domain of the database $D$ is defined as $\dom(D) = \bigcup_{R}
\bigcup_{A} \pi_A(R)$, with the union ranging over relation names $R$
in the schema and attributes $A$ of those relations. If we use bag interpretations of projection and union, it gives us a bag rather than a set. 
To capture this notion of the domain and distinguish different occurrences of the same element, we define the set of {\em positions} in a database
similarly to \cite{ALpods03}: $\Pos(D)$ is the set of triples
$(R,t,A)$, where $R$ is a relation, $t$ is a tuple in it, and $A$ is
an attribute of $R$. The value in a position $p=(R,t,A)$ is $\pvalue(p)
= t.A$. 

The idea is then to define assignments not as maps from variables to
values, but rather as maps from variables to {\em positions}, i.e.,
$\eta: \textrm{Variables} \to \Pos(D)$. We can then give the usual
declarative semantics to FO formulas, and it is the number of
assignments that provide multiplicities of query answers. For a query
$\phi(x_1,\dots,x_n)$ we would then have
$$\Ct {(a_1,\dots,a_n)} {\phi(D)} \ = \
\big|\{\eta \mid (D,\eta) \models \phi \text{ and }\pvalue(\eta(x_i))=a_i
\text{ for }i=1,\dots,n\}\big|$$
Again, this might look reasonable at first, but does not withstand
scrutiny. Consider a simple database $D$ with two unary relations $R(A)$ and
$S(A)$ and a single tuple $(a)$ in each of them -- so we do not even
have bags in $D$. There are exactly two positions $p_1$ and $p_2$ in
$D$, corresponding to the value $a$ in $R$ and in $S$, respectively,
and thus for the query $\phi(x) = R(x)$ only two possible assignments:
$\eta_1: x \mapsto p_1$ and $\eta_2: x \to p_2$. Under the usual
satisfaction of FO formulas we have $(D,\eta_1) \models \phi$ and
$(D,\eta_2) \models \phi$. Since $\pvalue(p_1)=\pvalue(p_2)=a$, this
means $\ct {a} {\phi(D)} = 2$, so suddenly the query output says that
there are two $a$s in $R$. In other words, with this semantics, we
cannot even get atomic formulas right.

\subsection{Algebraic semantics}

We now fix a countably infinite set of variables $V$, and recall that
constants populating databases come from a countably infinite set
$U$. A mapping $\mu$ is an element of $U^V$, i.e., a map that sends 
each variable $v\in V$ into $\mu(v)\in U$. The (set) semantics of an
FO formula $\phi(x_1,\dots,x_n)$ with respect to a database $D$ is
$\sem \phi D \subseteq U^V$. The answer to an FO query $\phi$ on $D$ is
then
$$\phi(D) \ = \ \{\big(\mu(x_1),\dots,\mu(x_n)\big) \mid \mu \in \sem
\phi D\}\,.$$
To define the set FO semantics, recall that $\Cyl_x(M)$, for
$M\subseteq U^V$ and a variable $x$, is the set of all
mappings  $\mu\in U^V$ that 
agree with some mapping $\mu'\in M$ on all variables in $V-\{x\}$. In
other words, this {\em cylindrification} operation extends $M$ by
providing a complete freedom of 
choosing the value of the mapping on $x$. Then the FO set semantics
can be defined as follows:

\OMIT{
\begin{itemize}
\item $\sem {R(\bar x)} D = \{\mu \mid \mu(\bar x) \in R\}$
\item $\sem {x=y} D = \{\mu \mid \mu(x) = \mu(y)\}$
  \item $\sem {\phi \wedge \psi} D = \sem {\phi} D \cap \sem {\psi} D$ 
  \item $\sem {\phi \vee \psi} D = \sem {\phi} D \cup \sem {\psi} D$ 
  \item $\sem {\neg\phi} D = U^V - \sem {\phi} D$
  \item $\sem {\exists x\,\phi} D = \Cyl_x\big(\sem {\phi} D\big)$
  \end{itemize}
}

\[
\begin{array}{rcl}
  \sem{R(\bar x)} D        & = & \{\mu \mid \mu(\bar x) \in R\} \\[2pt]
  \sem{x=y} D              & = & \{\mu \mid \mu(x) = \mu(y)\} \\[2pt]
  \sem{\phi \wedge \psi} D & = & \sem{\phi} D \cap \sem{\psi} D \\[2pt]
  \sem{\phi \vee \psi} D   & = & \sem{\phi} D \cup \sem{\psi} D \\[2pt]
  \sem{\neg\phi} D         & = & U^V - \sem{\phi} D \\[2pt]
  \sem{\exists x\,\phi} D  & = & \Cyl_x\big(\sem{\phi} D\big)
\end{array}
\]

Can we extend this very natural semantics to
bags? It works (for sets)  because many mappings, in
fact infinitely many of them, collapse under the set semantics to the
same tuple $\mu(\bar x)$ defined on free variables. Even if we look at
atoms, and assume we have, for example, two copies of $a$ in relation
$R$, how do we make sure that for $\phi(x)=R(x)$, the answer $\phi(D)$
contains two copies of $a$? There are infinitely many mappings in
$U^V$ for which $\mu(x)=a$, and restricting them to two means we have
to make one of infinitely many arbitrary choices of how to define
these mappings on other elements. There seems to be no method that is
not completely ad hoc to find an analog of the clean algebraic semantics
of FO under bags. 

\subsection{Tuple relational calculus}

Relational calculus comes in two versions: domain relational
calculus, more popular in textbooks due to its direct correspondence
to first-order predicate logic, and tuple relational calculus (TRC). The
latter is less prominent nowadays, but it had its time, notably
leading to an influential early query language proposal QUEL, which had
a strong influence on SQL, and in fact is still maintained by the
Actian Corporation \cite{actian-quel}.

Let us quickly recall the definition of TRC suitable for our
purposes. Its formulas are given by the grammar
$$\phi, \psi \quad \mbox{:=} \quad R(t) \ \mid \  t.i=t'.j \ \mid \  t.i = c \ \mid \ 
\phi\wedge\psi \ \mid \  \phi\vee\psi \ \mid \  \neg\phi \ \mid \  \exists t \in R\,
\phi \ \mid \  \forall t \in R\, \phi$$
where $R$ ranges over relations in the schema, $i, j$ over positive
integers, and $c$ over elements of $U$. Variables $t$ refer to tuples
in relations, and $t.i, t'.j$ to positions in them. For a database $D$ (for
now under set semantics) we define  
$\tup(D)$ as the set of all tuples in it, i.e., $\bigcup_R R$, viewing
each relation as a set of tuples of course.

The Tarskian semantics of TRC is defined in the standard way under
assignments $\eta$ that map variables to elements of $\tup(D)$. That
is:
\begin{itemize}
\item $(D,\eta)\models R(t)$ if $\eta(t)\in R$;
\item $(D,\eta)\models t.i=t'.j$ if the $i$th component of $\eta(t)$
  and the $j$th component of $\eta(t')$ are the same;
\item $(D,\eta)\models t.i=c$ if the $i$th component of $\eta(t)$ is $c$;
\item the semantics of $\wedge, \vee$, and $\neg$ is exactly the same
  as for domain relational calculus;
\item $(D,\eta)\models \exists t\in R\ \phi$ if there is a tuple $\bar
  a$ in $R$ such that $(D,\eta[\bar a/t])\models \phi$;
\item $(D,\eta)\models \forall t\in R\ \phi$ if for each tuple $\bar
  a$ in $R$ we have $(D,\eta[\bar a/t])\models \phi$.
\end{itemize}

A TRC query is of the form $\{\alpha \mid \phi(t_1,\ldots,t_n)\}$,
where $t_1,\dots,t_n$ are the free variables of $\phi$ and $\alpha$ is the
output list of terms $t_i.j$, telling which components of which tuples
form the output.

Our question now is: can we provide a declarative semantics for bag
databases using this formalism?

To extend TRC to bags, as before we must replace $\models$ with
$\models_k$ in a way that is consistent with the numbers of
occurrences of tuples in base relations. We then need to find
functions that provide counts for Boolean operations. Thus, at the
very least, we must have rules of the form:
\begin{itemize}
\item $(D,\eta)\models_k R(t)$ if $\Ct {\eta(t)}  R = k$;
  \item If $(D,\eta) \models_k \phi$ and $(D,\eta)\models_m \psi$, then
    $(D,\eta) \models_{f_{\vee}(k,m,D,\eta)} \phi\vee \psi$;
    \item If $(D,\eta) \models_k \phi$ and $(D,\eta)\models_m \psi$, then
    $(D,\eta) \models_{f_{\wedge}(k,m,D,\eta)} \phi\wedge \psi$;
    \item If $(D,\eta) \models_k \phi$, then
      $(D,\eta) \models_{f_{\neg}(k,D,\eta)} \neg\phi$.
\end{itemize}

Already with this we have the first impossibility result: we cannot
achieve consistency of Boolean operations with their intended bag
analogs (addition for union, minimum for intersection, monus for
difference). 
Note that when all relations are unary,
TRC collapses to domain relational calculus, since all variables,
bound and free, are unary tuples and thus range over the domain
of the database. Observe also that in the proof of Theorem \ref{no-boolean}, we
only used unary relations. Hence:

\begin{corollary}
  \label{no-boolean-trc}
There is no Tarskian bag semantics of TRC queries that is
simultaneously consistent with bag intersection and bag difference.  
Also there is no such semantics that satisfies De Morgan laws and
is simultaneously consistent with bag union and bag difference. 
  \end{corollary} 

Next we move to conjunctive queries, and prove that, similarly to the
domain relational case, there is no way of giving a declarative
Tarskian semantics that accounts simultaneously for join and
intersection.

To start with, we need a rule for equality. Since we no longer
quantify over elements of $\dom(D)$, explicit equality is necessary to
express intersections and joins. For example, testing if the
intersection of two unary tables $T, T'$ is not empty is done by
$\exists t \in T\ \exists t'\in T'\ t.1=t'.1$.
We assume that the equality rule is of the form
\begin{itemize}
\item $(D,\eta)\models_{f_=(D,\eta,x,y,i,j)} x.i=y.j$
\end{itemize}
with just one conidtion on function $f_=$, namely that it assigns the same
value to equality of two constants in the same database $D$ no matter
where they occur in a tuple. That is, if $t_1.i=t_2.j=t_3.k=t_4.\ell=c$,
then the equalities $t_1.i=t_2.j$ and $t_3.k=t_4.\ell$ will both result
in the same value of $f_=$ as ultimately we just evaluate $c=c$ and it
should not matter where $c$ comes from. Any reasonable semantics would
satisfy this condition. Our second assumption is that the function
$f_\wedge$ is symmetric and monotone in $k$ and $m$: the order of
conjuncts does not matter, and the more often a conjunct is satisfied,
the more often the conjunction is satisfied. Again, this only excludes
pathological semantics.

Our main result concerning conjunctive queries expressed in TRC is:

\begin{proposition}
  \label{np-join-intersection-trc}
  There is no Tarskian bag semantics of TRC queries that is simultaneously
  consistent with  join and intersection.
\end{proposition}

\noindent
{\em Proof}. 
Assume that we have two binary relations $R$ and $S$ and consider two
queries:
\begin{itemize}
  \item Their join on the condition that the second attribute of $R$
    equals the first attribute of $S$, expressed as $R(x) \wedge S(y)
    \wedge x.2=y.1$;
    \item Their intersection,  expressed as $R(x) \wedge S(y) \wedge
      x.1=y.1 \wedge x.2=y.2$.
\end{itemize}
Now assume a tuple $t=(c,c)$ occurs $n$ times in both $R$ and 
$S$. If the first query expresses bag join, the number of times the
output $(t,t)$ occurs in the result is $n^2$.
If the second query expresses bag intersection,
the number of times this tuple occurs in the result is $n$. 
Fixing our $D$ and $\eta$ that maps $x$ and $y$ to this tuple $(c,c)$,
we let $g(n) = f_=(D,\eta,x,y,i,j)$ where $i,j=1,2$. Note that due to
the genericity assumptions we made (the comparison is independent of
where a given value occurs; we cannot have $c=c$ return different
results when $c$ comes from different tuples) this function is only
dependent on $n$, for fixed $D, \eta$, and not on $i,j$ in $\{1,2\}$. 
We further let $h(k,m) = f_\wedge(k,m,D,\eta)$ for these chosen $D$
and $\eta$.

Then looking at the first expression parenthesized as $\big(R(x)
\wedge S(y)\big) \wedge x.2=y.1$ we arrive at an output
of size $h\big(h(n,n), g(n)\big)$. Looking at the second expression
parenthesized as $\big(R(x) \wedge S(y)\big) \wedge \big(x.1=y.1
\wedge x.2=y.2\big)$ we arrive at the output of size $h\Big(h(n,n),
\ h\big(g(n), g(n)\big)\Big)$.  We can also parenthesize the second expression as
$\Big(\big(R(x) \wedge S(y)\big) \wedge x.1=y.1\Big) \wedge
x.2=y.2$, resulting in $h\Big(h\big(h(n,n),g(n)\big), g(n)\Big)$.  Therefore

\OMIT{    
    \begin{itemize}
    \item $h(h(n,n), g(n)) = n^2$;
    \item $h(h(n,n), \ h(g(n), g(n)) = n$;
    \item   $h(h(h(n,n),g(n)), g(n)) = h(n^2, g(n)) = n$. 
    \end{itemize}
}

    \begin{align}
    h\Big(h(n,n),g(n)\Big) &= n^2
    \label{eq:first}\\
    h\Big(h(n,n),h\big(g(n),g(n)\big)\Big) &= n
    \label{eq:second}\\
    h\Big(h\big(h(n,n),g(n)\big),g(n)\Big)
    &= h\big(n^2,g(n)\big) = n
    \label{eq:third}
\end{align}

Recall that by      assumption,  $h$ is symmetric and grows with each
argument. 
    
    Let $n > 1$. From (\ref{eq:first}) and (\ref{eq:third}) we have 
$$h\big(h(n,n), g(n)\big) = n^2 > n = h(n^2, g(n))$$ and thus by monotonicity $h(n,n) >
    n^2$. Next from (\ref{eq:second}) and (\ref{eq:first}) we get 
$$h\Big(h(n,n), h\big(g(n),g(n)\big)\Big) = n < n^2 = h\big(h(n,n), g(n)\big)$$ and thus again
    by monotonicity we  have $h(g(n),g(n)) < g(n)$.

Now take two relations $R$ and $S$ in which $(c,c)$ occurs $n > 1$
times. If $g(n) \neq 1$, then we could take another pair of
relations in which such a tuple occurs $g(n)$ times and conclude that
$h(g(n),g(n)) > g(n)^2$ while it should be at most $g(n)$.  This tells
us that the only option for $g(n)$ is to be the constant function that
always returns $1$. Now we use (\ref{eq:first})--(\ref{eq:third}), 
which are true for all $n$. 
If $g(n)$ is the constant function that returns $1$, putting it in
(\ref{eq:third}) we have $h(n^2,1)=n$, and putting it in
(\ref{eq:first}) we have $h(h(n,n),1)=n^2$. 
Combining them
    gives $h(n,n)=n^4$. Now plugging this into (\ref{eq:second}) we
    get $n=h(h(n,n),h(1,1)) = h(n^4,1^4) = h(n^4,1) = n^2$, giving us
    the desired contradiction. \qed

\OMIT{
    Now we return to the 3 equations above which are true for all
    $n$. Putting $g(n)=1$, from the third equation we get
    $h(n^2,1)=n$, and from the first $h(h(n,n),1)=n^2$. Combining them
    gives $h(n,n)=n^4$. Now plugging this into the second equation we
    get $n=h(h(n,n),h(1,1)) = h(n^4,1^4) = h(n^4,1) = n^2$, giving us
    the desired contradiction. 
}
    
\section{Conclusion}
\label{concl:sec}

We have shown here that multiple reasonable attempts to provide a fully
declarative logical semantics of queries over bags are doomed to
fail. This goes for both the gold standard - the Tarskian semantics of
truth - and for several extensions. While not totally excluding the
possibility that one day we will find a theoretical abstraction that
provides a bag-based semantics for purely declarative languages, it is
still highly unlikely that such an abstraction would change the way in
which we provide semantics of query languages. An interesting analogy
here is the story of full abstraction in programming language
semantics. The question of full abstraction -- the tight
correspondence between operational and denotational  semantics of a
language -- was asked in \cite{Plotkin77}. It then took over 20 years to
provide a theoretical solution to this major open problem
\cite{AJM00,HO00}. The much-celebrated solution, however, has since
stayed largely in the realm of theoretical investigations, having an
indirect, rather than direct, impact of design of industrial
programming languages and the way their semantics is written.

Rather than just closing the question about declarativeness and
usefulness of bag semantics \cite{cidr27,NeumannL-cidr24}, we would
like to think of this  contribution as advancing two separate debates.  One of
them is the "what's after SQL" debate, that is gathering steam, given
the respectable age of the latter. In addition to the above-mentioned
TutorialD and Rel set-based languages without nulls
\cite{DarwenDate1995,Rel1,Rel2}, there are many interesting proposals
on the table, ranging from fixing SQL problems~\cite{NeumannL-cidr24,pipes,prql} to revisiting logical languages based on binary relations and Tarski's relation algebra \cite{FGLSBGVW15,remy-cidr}.  All of these proposals agree on 
declarativeness as the key feature of database languages that needs to
be kept. At the same time, many inherit SQL's bag semantics, staying
closer to the existing real-world model rather than the original
proposal of what relations should be \cite{Codd71}. New languages that
go beyond relational models (e.g., GQL, SPARQL) inherit SQL's
bag-based approach without questioning it much, although in both cases
multiplicities cause significant issues \cite{yottabyte,icdt23}. The
goal of this paper was to contribute to the language design debate by
showing the inherent limitations of declarativeness under the
bag-based data model and perhaps force a re-examination of some of the
concepts of newer proposals.

\OMIT{
The second question is what makes a language declarative? While we
seem to have settled on the logic=declarative and algebra=procedural
dichotomy, it was not always this way. In the ``great debate'' at
SIGFIDET in 1974, the criterion for a declarative language was
relational completeness without branching, explicit iteration, or
cursors.  Relational completeness itself was defined via the algebra,
so an algebraic language passed the test, unlike network-database
DBTG.  At about the same time, Codd's ALPHA language and relational
algebra were both viewed as {\em data sublanguages}, higher than
record-at-a-time access of pre-relational approaches. However, once
relational model won against low-level database programming, we
started paying attention to different levels of declarativeness of
data sublanguages, leading to the current separation. These basic
subjects are currently being revisited in analyses of query languages
in terms of their levels of declarativeness
\cite{Gatterbauer26a,Gatterbauer26b}, which may use our results as a
basis for formal analysis of such levels. 
}


The second question is:  what makes a language declarative? While we
seem to have settled on the \emph{logic=declarative} and \emph{algebra=procedural}
dichotomy, it was not always this way. In the ``great debate'' between
the relational and network camps at the 1974 ACM SIGFIDET workshop
\cite{Bachman74,CoddDate74}, the criterion proposed for supporting
non-programmers (what we would now call declarative) was
a relationally complete retrieval capability without branching,
explicit iteration, or cursors \cite{CoddDate74}. Relational
completeness itself was defined via the algebra \cite{Codd72}, so an
algebraic language passed the test, unlike the network-model DBTG
proposal \cite{DBTG71}. Codd himself argued that calculus-based data
sublanguages such as ALPHA were superior to algebraic ones, but that
algebraic ones were in turn superior to low-level procedural ones
\cite{Codd71}, and early relational systems viewed both ALPHA and the
relational algebra as raising the level of data sublanguages above the
record-at-a-time access of pre-relational systems.
However, once the relational model had won
against low-level database programming, we started paying attention to
different levels of declarativeness of data sublanguages, leading to
the current separation. These basic subjects are currently being
revisited in analyses of query languages in terms of their levels of 
declarativeness \cite{Gatterbauer26a,Gatterbauer26b}, which may use
our results as a basis for formal analysis of such levels.

\medskip
\noindent 
{\bf ACKNOWLEDGMENTS}. I am very grateful to Molham Aref and Wim Martens for many illuminating discussions on query language design and data semantics that led to the questions considered here. 



\bibliography{main}

@inproceedings{Albert91,
  author    = {Joseph Albert},
  title     = {Algebraic Properties of Bag Data Types},
  booktitle = {Proceedings of the 17th International Conference on Very Large Data Bases (VLDB)},
  pages     = {211--219},
  year      = {1991}
}

@article{GrumbachM96,
  author    = {St{\'e}phane Grumbach and Tova Milo},
  title     = {Towards Tractable Algebras for Bags},
  journal   = {Journal of Computer and System Sciences},
  volume    = {52},
  number    = {3},
  pages     = {570--588},
  year      = {1996},
  doi       = {10.1006/jcss.1996.0042}
}

@article{LibkinW97,
  author    = {Leonid Libkin and Limsoon Wong},
  title     = {Query Languages for Bags and Aggregate Functions},
  journal   = {Journal of Computer and System Sciences},
  volume    = {55},
  number    = {2},
  pages     = {241--272},
  year      = {1997},
  doi       = {10.1006/jcss.1997.1523}
}

@inproceedings{HernichK17,
  author    = {Andr{\'e} Hernich and Phokion G. Kolaitis},
  title     = {Foundations of Information Integration under Bag Semantics},
  booktitle = {Proceedings of the 32nd Annual ACM/IEEE Symposium on Logic in Computer Science (LICS)},
  pages     = {1--12},
  year      = {2017},
  doi       = {10.1109/LICS.2017.8005068}
}

@book{SuciuORK11,
  author    = {Dan Suciu and Dan Olteanu and Christopher R{\'e} and Christoph Koch},
  title     = {Probabilistic Databases},
  series    = {Synthesis Lectures on Data Management},
  publisher = {Morgan {\&} Claypool Publishers},
  year      = {2011},
  doi       = {10.2200/S00362ED1V01Y201105DTM016}
}

@inproceedings{NeumannL-cidr24,
  author       = {Thomas Neumann and
                  Viktor Leis},
  title        = {A Critique of Modern {SQL} and a Proposal Towards a Simple and Expressive
                  Query Language},
  booktitle    = {14th Conference on Innovative Data Systems Research, {CIDR} 2024,
                  Chaminade, HI, USA, January 14-17, 2024},
  publisher    = {www.cidrdb.org},
  year         = {2024},
  url          = {https://www.cidrdb.org/cidr2024/papers/p48-neumann.pdf},
  bibsource    = {dblp computer science bibliography, https://dblp.org}
}

@inproceedings{Rel1,
  author       = {Molham Aref and
                  Paolo Guagliardo and
                  George Kastrinis and
                  Leonid Libkin and
                  Victor Marsault and
                  Wim Martens and
                  Mary McGrath and
                  Filip Murlak and
                  Nathaniel Nystrom and
                  Liat Peterfreund and
                  Allison Rogers and
                  Cristina Sirangelo and
                  Domagoj Vrgo\v{c} and
                  David Zhao and
                  Abdul Zreika},
  editor       = {Volker Markl and
                  Joseph M. Hellerstein and
                  Azza Abouzied},
  title        = {Rel: {A} Programming Language for Relational Data},
  booktitle    = {International Conference on Management of Data (SIGMOD)},
  pages        = {283--296},
  publisher    = {{ACM}},
  year         = {2025},
  url          = {https://doi.org/10.1145/3722212.3724450},
  doi          = {10.1145/3722212.3724450},
  bibsource    = {dblp computer science bibliography, https://dblp.org}
}

@article{Rel2,
  author       = {Molham Aref and
                  Paolo Guagliardo and
                  George Kastrinis and
                  Leonid Libkin and
                  Victor Marsault and
                  Wim Martens and
                  Mary McGrath and
                  Filip Murlak and
                  Nathaniel Nystrom and
                  Liat Peterfreund and
                  Allison Rogers and
                  Cristina Sirangelo and
                  Domagoj Vrgo\v{c} and
                  David Zhao and
                  Abdul Zreika},
  title        = {Relational Programming in Rel},
  journal      = {{SIGMOD} Rec.},
  volume       = {55},
  number       = {1},
  pages        = {97--104},
  year         = {2026},
  url          = {https://doi.org/10.1145/3810900.3810918},
  doi          = {10.1145/3810900.3810918},
  bibsource    = {dblp computer science bibliography, https://dblp.org}
}

@book{codd-book,
    author = {E. F. Codd},
title = {The Relational Model for Database Management},
year = {1990},
publisher = {Addison-Wesley}
}

@inproceedings{Codd71,
  author       = {E. F. Codd},
  editor       = {Edgar F. Codd and
                  Albert L. Dean Jr.},
  title        = {A Database Sublanguage Founded on the Relational Calculus},
  booktitle    = {Proceedings of 1971 {ACM-SIGFIDET} Workshop on Data Description, Access
                  and Control, San Diego, California, USA, November 11-12, 1971},
  pages        = {35--68},
  publisher    = {{ACM}},
  year         = {1971},
  url          = {https://doi.org/10.1145/1734714.1734718},
  doi          = {10.1145/1734714.1734718},
  bibsource    = {dblp computer science bibliography, https://dblp.org}
}

@inproceedings{BertossiGottlobPichler2019,
  author    = {Leopoldo Bertossi and Georg Gottlob and Reinhard Pichler},
  title     = {Datalog: Bag Semantics via Set Semantics},
  booktitle = {22nd International Conference on Database Theory (ICDT 2019)},
  series    = {LIPIcs},
  volume    = {127},
  pages     = {16:1--16:19},
  year      = {2019},
  publisher = {Schloss Dagstuhl--Leibniz-Zentrum f{\"u}r Informatik},
  doi       = {10.4230/LIPIcs.ICDT.2019.16}
}

@inproceedings{MumickPirahesh1990,
  author    = {Inderpal Singh Mumick and Hamid Pirahesh and Raghu Ramakrishnan},
  title     = {The Magic of Duplicates and Aggregates},
  booktitle = {Proceedings of the 16th International Conference on Very Large Data Bases (VLDB)},
  pages     = {264--277},
  year      = {1990},
  publisher = {Morgan Kaufmann}
}

@inproceedings{yottabyte,
  author    = {Arenas, Marcelo and Conca, Sebasti\'{a}n and P\'{e}rez, Jorge},
  title     = {Counting Beyond a Yottabyte, or How {SPARQL} 1.1 Property Paths Will Prevent Adoption of the Standard},
  booktitle = {Proceedings of the 21st International Conference on World Wide Web},
  series    = {WWW '12},
  year      = {2012},
  pages     = {629--638},
  address   = {Lyon, France},
  publisher = {ACM},
  doi       = {10.1145/2187836.2187922}
}

@article{DarwenDate1995,
  author    = {Darwen, Hugh and Date, C. J.},
  title     = {The third manifesto},
  journal   = {ACM SIGMOD Record},
  volume    = {24},
  number    = {1},
  pages     = {39--49},
  year      = {1995},
  publisher = {Association for Computing Machinery},
  doi       = {10.1145/202660.202667}
}

@misc{prql,
  author       = {{PRQL}},
  title        = {{PRQL}: Pipelined Relational Query Language},
  year         = {2022},
  howpublished = {\url{https://github.com/PRQL/prql}},
  note         = {A modern, pipelined SQL replacement that compiles to SQL}
}

@article{pipes,
  author    = {Jeff Shute and Shannon Bales and Matthew Brown and Jean-Daniel Browne and Brandon Dolphin and Romit Kudtarkar and Andrey Litvinov and Jingchi Ma and John D. Morcos and Michael Shen and David Wilhite and Xi Wu and Lulan Yu},
  title     = {SQL Has Problems. We Can Fix Them: Pipe Syntax in SQL},
  journal   = {Proc. VLDB Endow.},
  volume    = {17},
  number    = {12},
  pages     = {4051--4063},
  year      = {2024},
  doi       = {10.14778/3685800.3685826}
}

@incollection{graedel2021semiring,
  author    = {Erich Gr{\"a}del},
  title     = {Semiring Provenance for First-Order Model Checking and Database Query Evaluation},
  booktitle = {Theory and Applications of Relational Structures as Knowledge Representations},
  series    = {Lecture Notes in Computer Science},
  volume    = {12600},
  pages     = {1--24},
  publisher = {Springer},
  year      = {2021}
}

@article{cheney2009provenance,
  author    = {James Cheney and Laura Chiticariu and Wang-Chiew Tan},
  title     = {Provenance in Databases: Why, How, and Where},
  journal   = {Foundations and Trends in Databases},
  volume    = {1},
  number    = {4},
  pages     = {379--474},
  year      = {2009},
  publisher = {Now Publishers}
}

@article{ioannidis1995containment,
  author    = {Yannis E. Ioannidis and Raghu Ramakrishnan},
  title     = {Containment of Conjunctive Queries: Beyond Relations as Sets},
  journal   = {ACM Transactions on Database Systems (TODS)},
  volume    = {20},
  number    = {3},
  pages     = {288--324},
  year      = {1995}
}

@article{bistarelli1997semiring,
  author    = {Stefano Bistarelli and Ugo Montanari and Francesca Rossi},
  title     = {Semiring-Based Constraint Satisfaction and Optimization},
  journal   = {Journal of the ACM},
  volume    = {44},
  number    = {2},
  pages     = {201--236},
  year      = {1997}
}

@techreport{ISO_SQL_Foundation_2023,
  author      = {{ISO/IEC}},
  title       = {Information technology -- Database languages -- {SQL} -- Part 2: Foundation ({SQL}/Foundation)},
  type        = {International Standard},
  number      = {ISO/IEC 9075-2:2023},
  institution = {International Organization for Standardization},
  year        = {2023},
  address     = {Geneva, Switzerland}
}

@inproceedings{ChaudhuriV93,
  author    = {Surajit Chaudhuri and
               Moshe Y. Vardi},
  title     = {Optimization of Real Conjunctive Queries},
  booktitle = {Proceedings of the Twelfth ACM SIGACT-SIGMOD-SIGART Symposium on Principles of Database Systems (PODS)},
  pages     = {59--70},
  year      = {1993},
  publisher = {ACM Press},
  doi       = {10.1145/153850.153856}
}

@inproceedings{souffle,
  author    = {Herbert Jordan and Bernhard Scholz and Pavle Suboti{\'c}},
  title     = {Souffl{\'e}: On Synthesis of Program Analyzers},
  booktitle = {Proceedings of the 28th International Conference on Computer Aided Verification (CAV 2016)},
  series    = {Lecture Notes in Computer Science},
  volume    = {9780},
  pages     = {422--430},
  publisher = {Springer},
  year      = {2016},
  doi       = {10.1007/978-3-319-41540-6_23}
}

@inproceedings{logicblox,
  author    = {Molham Aref and Balder {ten} Cate and Todd J. Green and Benny Kimelfeld and Dan Olteanu and Emir Pasalic and Todd L. Veldhuizen and Geoffrey Washburn},
  title     = {Design and Implementation of the {LogicBlox} System},
  booktitle = {Proceedings of the 2015 ACM SIGMOD International Conference on Management of Data (SIGMOD 2015)},
  pages     = {1371--1382},
  publisher = {ACM},
  year      = {2015},
  doi       = {10.1145/2723372.2742796}
}

@inproceedings{cidr27,
  author    = {Molham Aref and Leonid Libkin and Wim Martens},
  title     = {Time to move on: querying without bags and nulls},
  booktitle = {Proceedings of CIDR},
  year      = {2027},
  note      = {Available at https://arxiv.org/abs/2608.10863}
}

@inproceedings{Gatterbauer26a,
  author       = {Wolfgang Gatterbauer},
  title        = {A Tutorial on Relational Language Design},
  booktitle    = {Companion of the International Conference on Management of Data, {SIGMOD}
                  Companion 2026, Bengaluru, India, 31 May 2026 - 5 June 2026},
  pages        = {550--555},
  publisher    = {{ACM}},
  year         = {2026},
  url          = {https://doi.org/10.1145/3788853.3801875},
  doi          = {10.1145/3788853.3801875},
  bibsource    = {dblp computer science bibliography, https://dblp.org}
}

@article{Gatterbauer26b,
  author       = {Wolfgang Gatterbauer},
  title        = {An Extended Tutorial and Vocabulary for Relational Language Design
                  in an Era of AI-Assisted Query Generation},
  journal      = {Proc. {VLDB} Endow.},
  volume       = {19},
  number       = {12},
  pages        = {4932--4938},
  year         = {2026},
  url          = {https://www.vldb.org/pvldb/vol19/p4932-gatterbauer.pdf},
  bibsource    = {dblp computer science bibliography, https://dblp.org}
}

@inproceedings{KonstantinidisM19,
  author       = {George Konstantinidis and
                  Fabio Mogavero},
  editor       = {Dan Suciu and
                  Sebastian Skritek and
                  Christoph Koch},
  title        = {Attacking {Diophantus}: Solving a Special Case of Bag Containment},
  booktitle    = {Proceedings of the 38th {ACM} {SIGMOD-SIGACT-SIGAI} Symposium on Principles
                  of Database Systems, {PODS} 2019, Amsterdam, The Netherlands, June
                  30 - July 5, 2019},
  pages        = {399--413},
  publisher    = {{ACM}},
  year         = {2019},
  url          = {https://doi.org/10.1145/3294052.3319689},
  doi          = {10.1145/3294052.3319689},
  bibsource    = {dblp computer science bibliography, https://dblp.org}
}

@article{ALpods03,
  author       = {Marcelo Arenas and
                  Leonid Libkin},
  title        = {An information-theoretic approach to normal forms for relational and
                  {XML} data},
  journal      = {Journal of the {ACM}},
  volume       = {52},
  number       = {2},
  pages        = {246--283},
  year         = {2005},
  url          = {https://doi.org/10.1145/1059513.1059519},
  doi          = {10.1145/1059513.1059519},
  bibsource    = {dblp computer science bibliography, https://dblp.org}
}

@article{Plotkin77,
  author  = {Gordon D. Plotkin},
  title   = {{LCF} Considered as a Programming Language},
  journal = {Theoretical Computer Science},
  volume  = {5},
  number  = {3},
  pages   = {223--255},
  year    = {1977},
  doi     = {10.1016/0304-3975(77)90044-5}
}

@article{AJM00,
  author  = {Samson Abramsky and Radha Jagadeesan and Pasquale Malacaria},
  title   = {Full Abstraction for {PCF}},
  journal = {Information and Computation},
  volume  = {163},
  number  = {2},
  pages   = {409--470},
  year    = {2000},
  doi     = {10.1006/inco.2000.2930}
}

@article{HO00,
  author  = {J. Martin E. Hyland and C.-H. Luke Ong},
  title   = {On Full Abstraction for {PCF}: {I}, {II}, and {III}},
  journal = {Information and Computation},
  volume  = {163},
  number  = {2},
  pages   = {285--408},
  year    = {2000},
  doi     = {10.1006/inco.2000.2917}
}

@inproceedings{CoddDate74,
  author    = {E. F. Codd and C. J. Date},
  title     = {Interactive Support for Non-Programmers: The Relational
               and Network Approaches},
  booktitle = {Proceedings of the 1974 ACM SIGMOD Workshop on Data
               Description, Access and Control, Volume 2 (Data Models:
               Data-Structure-Set versus Relational)},
  editor    = {Randall Rustin},
  pages     = {11--41},
  publisher = {ACM},
  year      = {1974},
  doi       = {10.1145/800297.811529}
}

@inproceedings{Bachman74,
  author    = {Charles W. Bachman},
  title     = {The Data-Structure-Set Model},
  booktitle = {Proceedings of the 1974 ACM SIGMOD Workshop on Data
               Description, Access and Control, Volume 2 (Data Models:
               Data-Structure-Set versus Relational)},
  editor    = {Randall Rustin},
  pages     = {1--10},
  publisher = {ACM},
  year      = {1974}
}

@book{DBTG71,
  author    = {{CODASYL Data Base Task Group}},
  title     = {Data Base Task Group Report to the {CODASYL} Programming
               Language Committee, April 1971},
  publisher = {ACM},
  address   = {New York},
  year      = {1971}
}

@incollection{Codd72,
  author    = {E. F. Codd},
  title     = {Relational Completeness of Data Base Sublanguages},
  booktitle = {Data Base Systems},
  editor    = {Randall Rustin},
  series    = {Courant Computer Science Symposia Series},
  volume    = {6},
  pages     = {65--98},
  publisher = {Prentice-Hall},
  year      = {1972}
}

@inproceedings{icdt23,
  author       = {Nadime Francis and
                  Am{\'{e}}lie Gheerbrant and
                  Paolo Guagliardo and
                  Leonid Libkin and
                  Victor Marsault and
                  Wim Martens and
                  Filip Murlak and
                  Liat Peterfreund and
                  Alexandra Rogova and
                  Domagoj Vrgo\v{c}},
  editor       = {Floris Geerts and
                  Brecht Vandevoort},
  title        = {A Researcher's Digest of {GQL}},
  booktitle    = {26th International Conference on Database Theory, {ICDT} 2023, Ioannina,
                  Greece, March 28-31, 2023},
  series       = {LIPIcs},
  volume       = {255},
  pages        = {1:1--1:22},
  publisher    = {Schloss Dagstuhl - Leibniz-Zentrum f{\"{u}}r Informatik},
  year         = {2023},
  url          = {https://doi.org/10.4230/LIPIcs.ICDT.2023.1},
  doi          = {10.4230/LIPICS.ICDT.2023.1},
  bibsource    = {dblp computer science bibliography, https://dblp.org}
}

@manual{actian-quel,
  author       = {{Actian Corporation}},
  title        = {Actian Ingres 12.1 QUEL Reference Guide},
  year         = {2026},
  month        = {sep},
  url          = {https://docs.actian.com/actianingres/12.1/QUELRef/Introduction.htm},
  note         = {Accessed: 2026-11-28}
}

@misc{remy-cidr,
      title={Revisiting the Algebraic Foundation of Relational Data}, 
      author={Yisu Remy Wang and Paul Talma},
      year={2026},
      eprint={2607.26356},
      archivePrefix={arXiv},
      primaryClass={cs.DB},
      url={https://arxiv.org/abs/2607.26356}, 
      note = {To appear in CIDR'27}
}

@article{FGLSBGVW15,
  author       = {George H. L. Fletcher and
                  Marc Gyssens and
                  Dirk Leinders and
                  Dimitri Surinx and
                  Jan Van den Bussche and
                  Dirk Van Gucht and
                  Stijn Vansummeren and
                  Yuqing Wu},
  title        = {Relative expressive power of navigational querying on graphs},
  journal      = {Inf. Sci.},
  volume       = {298},
  pages        = {390--406},
  year         = {2015},
  url          = {https://doi.org/10.1016/j.ins.2014.11.031},
  doi          = {10.1016/J.INS.2014.11.031},
  bibsource    = {dblp computer science bibliography, https://dblp.org}
}

\end{document}